\documentclass[11pt]{article}

\usepackage[a4paper,margin=1in]{geometry}
\usepackage{times}
\usepackage{graphicx}
\usepackage{amsmath}
\usepackage{xcolor}
\usepackage{tabularx}
\usepackage{booktabs}
\usepackage[numbers,super,sort&compress]{natbib}
\usepackage{xurl}
\usepackage[hidelinks]{hyperref}
\usepackage{setspace}
\usepackage{marvosym}
\usepackage[backgroundcolor=gray!10,linecolor=gray!50,linewidth=1pt]{mdframed}

\graphicspath{{figures/}}

\begin{document}
\onehalfspacing

\noindent{\large\textbf{Perspective}}

\vspace{1em}
\noindent{\LARGE\textbf{Making AI exposure meaningful: understanding potential, not prediction}}

\vspace{1em}
\noindent\textbf{Morgan R. Frank$^{1,2}$\Letter, Daniel Rock$^{2,3,4}$, Matthew Beane$^{2,5}$ and Benjamin Labaschin$^{6}$}

\vspace{0.5em}
{\small\noindent
$^1$Department of Design and Innovation, Weatherhead School of Management, Case Western Reserve University, Cleveland, OH, USA.
$^2$Digital Economy Lab, Institute for Human-Centered Artificial Intelligence, Stanford University, Stanford, CA, USA.
$^3$The Wharton School, University of Pennsylvania, Philadelphia, PA, USA.
$^4$AI \& Economy Program, Google, Mountain View, CA, USA.
$^5$Technology Management Department, University of California, Santa Barbara, Santa Barbara, CA, USA.
$^6$Levangie Laboratories, San Francisco, CA, USA.
\Letter\ e-mail: \href{mailto:mrfrank@case.edu}{mrfrank@case.edu}\par}

\vspace{1.5em}
\noindent\textbf{AI exposure measures are widely cited in media and policy discussions as evidence that AI will eliminate jobs, but this reading goes well beyond what they show. Exposure indicates where work could change, not whether, when or how change will occur. In this Perspective, we diagnose four failure modes in how exposure is measured and communicated: ambiguity about what is being measured, unquantified uncertainty, restrictive representations of work and the omission of adoption context. We describe what better measurement looks like, including activity-based representations of work, continuous semantic measures of how closely tasks overlap with AI capabilities, and uncertainty intervals. We then set out a research agenda linking exposure to adoption, task change, job restructuring and job loss, and offer guidance for policy makers and the public on reading exposure evidence. Exposure measures are valuable inputs to downstream analysis, but they are not stand-alone forecasts of wages, employment or training needs.}

\vspace{1.5em}

Advances in generative AI, and large language models (LLMs) in particular, have fueled headlines about AI's potential to disrupt jobs. In August 2024 alone, the Financial Times, the BBC and Bloomberg Law each ran stories on AI-driven job loss\cite{ft2024banks,bbc2024klarna,bloomberg2024ai}. Such coverage reflects genuine public interest in whether AI will eliminate jobs, but it also reflects a widespread confusion between \textit{exposure} (where AI \textit{could} change work) and \textit{prediction} (what will actually happen).

That confusion is consequential. It shapes workforce training investments, legislative responses and workers' own career decisions. It also shapes political attitudes: framing AI as labor-replacing rather than labor-complementing measurably reduces perceived democratic legitimacy and political engagement\cite{granulo2026perceiving}. Academics have responded to the same public interest with thousands of articles and preprints since 2023 describing AI capabilities and the work exposed to them. But these studies vary widely in method and conclusion, and policy makers, employers and workers are left without guidance on which estimates to trust. A headline claiming that 40\% of jobs are exposed to AI and another claiming only 5\% may both be technically defensible, yet neither tells a policy maker what to do.

\begin{figure}[t]
    \centering
    \includegraphics[width=\textwidth,trim=0cm 0cm 0cm 6cm,clip]{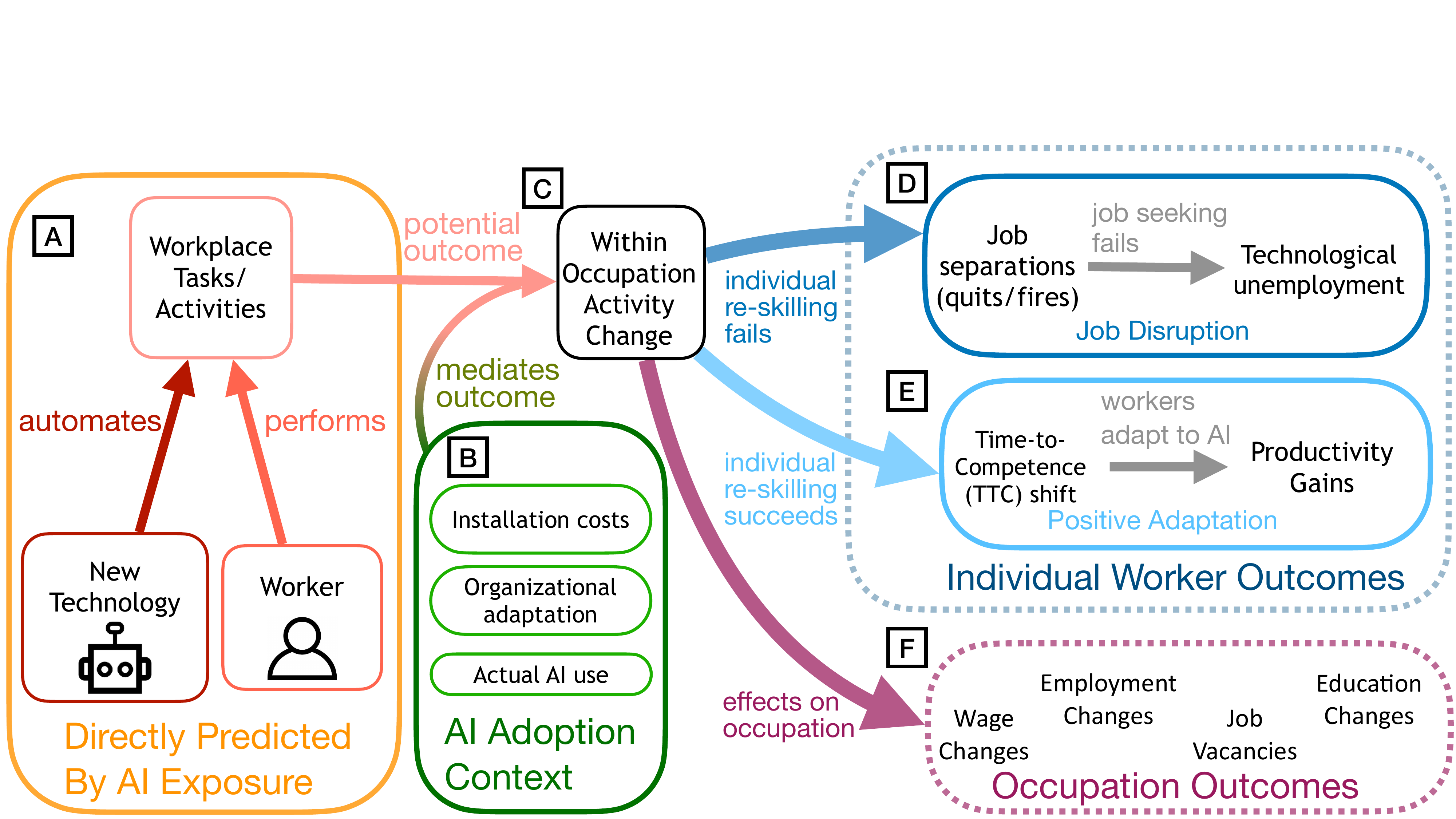}
    \caption{\textbf{Towards a holistic view of AI exposure and its potential consequences for labor.}
    \textbf{A},~AI exposure studies use various methods and data to identify which workplace activities could be performed by AI or by workers.
    \textbf{B},~Cost-effectiveness and firms' willingness to invest in AI mediate the translation of exposure into change, and the form of change depends on actual use.
    \textbf{C},~The most frequent outcome will be changes to the activities an occupation requires, but large enough changes can disrupt jobs and alter occupation-level statistics.
    \textbf{D},~Workers who fail to adjust to AI may lose their jobs.
    \textbf{E},~Workers who adjust may gain productivity and, potentially, supplant workers who do not.
    \textbf{F},~Separately, occupation characteristics such as wages, employment and educational requirements may change.}
    \label{fig:schematic}
\end{figure}

Understanding why requires knowing how these studies are built. Because AI systems now generate content, reason and write code, they can change work across a far broader range of occupations than earlier information technologies, which primarily affected routine manual and cognitive tasks\cite{autor2003skill,eloundou2024gpts}. Adoption has been rapid\cite{bick2026rapid,humlum2025large}. Rather than measuring AI use directly, research has centered on `AI exposure': estimates of the occupations, workers and workplace activities that \textit{could} be changed by AI (Fig.~\ref{fig:schematic}A)\cite{brynjolfsson2017can,brynjolfsson2018what,felten2018method,felten2023occupational,eloundou2024gpts,hampole2025artificial}. Methods range from expert assessment and task-based frameworks\cite{frey2017the}, to natural language processing (NLP) comparisons between job descriptions and AI capabilities using job postings\cite{goldfarb2023could,teutloff2025winners}, AI patents\cite{webb2019impact} or occupation-specific benchmarks\cite{achiam2023gpt}, to investment-based measures that trace where AI startups build products\cite{fenoaltea2026follow,demirev2026ai}. A parallel literature runs field and lab experiments on early adoption in customer service\cite{brynjolfsson2023generative}, software development\cite{cui2026effects,peng2023impact,hoffmann2024generative}, design\cite{menold2026greater} and writing\cite{noy2023experimental}. Each method has distinct advantages and limitations of validity and generalizability\cite{feng2026artificial}.

What these measures share is that they indicate the technological potential for change in how a task is done, and that they are routinely granted predictive validity they do not have. As Eloundou and colleagues argue\cite{eloundou2024gpts}, LLMs are general-purpose technologies\cite{bresnahan1995general,lipsey2005economic}, so their use drives wide-ranging changes that frustrate attempts to model their ultimate effects on labor market equilibria. Fixing this is not a problem for any one discipline. Exposure scores are built with the tools of machine learning and NLP, interpreted through labor economics, realized or not through organizational practice inside firms, and consumed as evidence by policy makers and the public. Each community holds part of the answer and none holds all of it, which is why the failure modes we describe have persisted. We first explain why exposure is not prediction, then describe what better measurement looks like, then set out the research needed to connect exposure to labor outcomes, and finally offer guidance on reading and using exposure evidence responsibly.

\section*{Why exposure is not prediction}

Exposure studies are routinely read as showing that work \textit{will be} automated by AI. Most make no such claim, because their methods cannot support it. Exposure does not predict job loss, nor is it necessarily bad for exposed workers or firms: LLMs have been shown to improve the performance of low performers across a variety of tasks\cite{autor2024applying,dell2023navigating,brynjolfsson2023generative,cui2026effects}. Exposure measures can be used effectively only if four limitations are recognized.

First, exposure estimates are forward-looking and therefore carry considerable uncertainty. They depend on a snapshot of technological capability, on a scoring method with its own error structure, and on non-technical barriers to adoption. Even setting error aside, AI may substitute for or complement workers, and what happens to employment or wages is determined by labor market dynamics. How business processes are re-engineered around AI, organizational structure, information asymmetries, factor productivities, the creation of new tasks, differences in expertise and ordinary capital accumulation all alter the trajectory of employment\cite{acemoglu2011skills,brynjolfsson2017can,acemoglu2018race,bresnahan2024innovation,autor2024applying,ide2024turing,thompson2024model,feng2026artificial}. Exposure analyses are often used to motivate an optimistic framing of AI as augmenting workers and adding jobs. But even with explicit measures of task automation or augmentation, an analyst knows too little to say much about labor demand: automating one task to free a worker's time may be an employment boon, whereas augmenting one worker to do the work of many may cause job loss. This is part of why studies of the same technology, published at the same time, reach different results\cite{zarifhonarvar2024economics,eloundou2024gpts,felten2023occupational,svanberg2024beyond,benitez2024mirror,hampole2025artificial}.

Second, exposure highlights where change might occur but not what the change will be. It is better understood as a measure of risk or volatility in work. It cannot distinguish rising employment or wages from a need to reskill or job loss. Even `positive use' at the task level can raise unemployment through re-bundling and scale effects, which is why exposure alone is not a prediction of labor demand. Some studies impose additional structure to recover estimates of job loss, but these admit many possibilities\cite{baily2023machines,filippucci2024miracle,acemoglu2025simple}. Answering such questions requires data on work and employment. Using payroll data, Brynjolfsson and colleagues report that early-career workers in highly exposed occupations have faced a more challenging labor market since the launch of ChatGPT\cite{BrynjolfssonChandarChen2025}. Other studies find no change in the US occupational mix after ChatGPT's launch\cite{Gimbelaiimpact2025}, or that unemployment risk for exposed workers rose in early 2022, months before widespread commercial adoption of LLMs\cite{frank2026ai}; a subsequent revision of the payroll study brought its conclusions closer to these. None of these outcomes followed from exposure scores alone. Exposure is useful for posing labor market questions, but answering them requires merging in other data.

Third, exposure is assigned to tasks or occupations, ignoring the context in which work is done (Fig.~\ref{fig:schematic}B). Firms employing similar workers may hold very different capital with which to invest in AI, and large firms are better equipped to invest, adjust and benefit\cite{svanberg2024beyond,brynjolfsson2021productivity,mcelheran2024ai,hampole2025artificial}. Workers in the same occupation with the same estimated exposure can therefore experience entirely different consequences.

Fourth, both AI and work are dynamic. Studies of AI's effects typically describe one vintage of the technology. Common labor taxonomies such as O*NET are informative but rigid abstractions of jobs; the boundaries they draw around tasks, jobs, teams, firms and markets shape data construction and therefore conclusions. They also limit portability: measures built on US taxonomies do not transfer cleanly to labor markets with different occupational structures\cite{eganadelsol2026artificial,lee2026occupational}. Given a taxonomy and a scoring method, exposure data are strictly an estimate of where today's work might change, omitting both the labor implications of those changes and the likelihood that they are realized at all. Determining AI's effect on equilibrium outcomes such as wages or employment requires credible reduced-form causal designs or structural models. Exposure can serve as an input to such models but is insufficient on its own.

\section*{Barriers to using exposure and how to address them}

Here we identify four barriers to the effective use of exposure scores and propose a solution for each (Table~\ref{tbl:resolution}). The list is not exhaustive.

\subsection*{Ambiguity about AI and job disruption}

Why can so many exposure studies coexist, even for the same technology over the same period? One reason is that they are ambiguous about what they measure. Every study shares the motivation that AI could disrupt jobs, but they differ in what they mean by `AI' and by `job disruption'. AI can refer to computer vision, robotics, autonomous vehicles or LLMs. An early, widely cited study estimates occupations' `computerisation'\cite{frey2017the}, whereas later studies specify supervised machine learning\cite{brynjolfsson2018what}, generative AI\cite{felten2023occupational} or LLMs\cite{eloundou2024gpts,zarifhonarvar2024economics}. Even these remain ambiguous: generative AI may refer to LLMs, image generators, website generators and more. Job disruption is more ambiguous still. It may refer to an occupation (Fig.~\ref{fig:schematic}F), where it can mean shifting skill demands or changing wages or employment (Fig.~\ref{fig:schematic}C), or to individual workers (Fig.~\ref{fig:schematic}D,e), where it can mean reskilling, separation, unemployment or relocation.

Subtle differences between similar approaches can generate false disagreement, when the variety of approaches should be a research asset. Studies from before 2022 focused on task-level exposure and suggest a flat or negative correlation between wages and exposure\cite{brynjolfsson2017can,brynjolfsson2018what}, whereas later studies suggest a positive one\cite{felten2023occupational,eloundou2024gpts}. More generally, exposure scores are not consistent over time\cite{frank2025ai}. This looks like disagreement, but the studies describe different technologies: supervised machine learning before 2022 and LLMs after. Meta-analyses may even reveal combinations of scores that better predict labor outcomes, such as a worker's probability of claiming unemployment\cite{frank2025ai}.

The solution is to remove the ambiguity. Studies should give specific examples of the technology they include, justify why their data describe its capabilities, and specify the type of disruption their score is meant to describe. It then becomes possible to benchmark estimates across studies against matching outcome data. Studies of skill change might compare exposure with shifting skill demands in O*NET or job postings (Fig.~\ref{fig:schematic}C)\cite{palmedo2026ai}; studies of separations might use the Job Openings and Labor Turnover Survey or Local Area Unemployment Statistics from the US Bureau of Labor Statistics (Fig.~\ref{fig:schematic}D), or state unemployment insurance records\cite{frank2026ai}.

\subsection*{Uncertainty in exposure estimates}

Exposure scores are predictions about where technology will affect work and are subject to measurement error and bias. Uncertainty is not itself a problem, provided it is quantified and communicated. Many studies estimate task-level exposure\cite{brynjolfsson2018what,felten2018method,arntz2016risk,eloundou2024gpts} and then aggregate it to occupations using task importance weights. A comparison of recent metrics finds that they broadly agree but disagree most about the occupations they rate as highly exposed\cite{gimbel2026labormarket}, precisely those that attract policy attention. Tasks are variably important to occupations, and the exposure of each task is itself uncertain.

Studies should therefore report how their results vary with their assumptions: for example, how the number of exposed workers changes with the minimum fraction of exposed tasks\cite{eloundou2024gpts} or the minimum task-level score at which a task counts as exposed, and how robust results are to alternative task weightings. Such analyses create cones of uncertainty around labor outcomes, analogous to the cone on a hurricane forecast map, and supply better inputs to structural research that moves beyond exposure to predictions grounded in labor market equilibria.

\subsection*{Representing the capabilities of workers and AI}

There is also uncertainty in the data relating tasks and skills to occupations and workers\cite{frank2019toward}. Most studies rely on O*NET\cite{eloundou2024gpts,frey2017the,alabdulkareem2018unpacking} or job postings\cite{azar2020concentration,goldfarb2023could,eisfeldt2023generative}. O*NET revisits each occupation only about every five years, and its skill taxonomy changes little, so new AI-related skills may go unrecorded. Job postings are more dynamic, but some requested skills are transient trends and online postings skew toward certain industries and employers.

Exposure research needs representations of work robust enough for comparison across occupations yet dynamic enough to capture change. Word embeddings offer one path. Embedding models can be tuned to represent semantic similarities among firms, occupations, industries or skills\cite{kim2024labor}, or tuned on observed career moves of academics\cite{murray2023unsupervised} and of workers across industries\cite{vafa2022career} and firms\cite{hampole2025artificial}. Because embeddings can compare any pair of texts, they can incorporate free-form descriptions of work in one framework. We suggest retaining human-familiar terms such as skills, tasks and roles only where needed for comparability with O*NET or job postings, and otherwise building embeddings on activity descriptions and observed career flows.

This is a conceptual shift, not merely a data substitution. Studies using O*NET typically reduce its continuous importance ratings to a binary threshold, so overlap between occupations becomes a count of shared labels. Embeddings instead place occupations and tasks in a continuous space in which distance measures relatedness. In a well-tuned space, vector arithmetic can show how de-emphasizing an activity, perhaps because AI has automated it, shifts an occupation toward alternatives:
\begin{itemize}
	\item $\text{Financial Analyst} - \text{Investment Bank} + \text{Government} \approx \text{Budget/Policy Analyst}$
	\item $\text{Nurse Practitioner} - \text{Clinical Practice} + \text{Education} \approx \text{Nursing Professor}$
	\item $\text{Software Engineer} - \text{Code Writing} + \text{AI Code Generation} \approx \text{AI Systems Engineer}$
	\item $\text{Copywriter} - \text{Draft Writing} + \text{AI Content Generation} \approx \text{Content Strategist}$
\end{itemize}
Two occupations can thus be close without sharing a skill label, and the geometry can shift as AI evolves without waiting for O*NET updates. Scores built on embedding distances should be read as a spectrum of relatedness rather than a binary exposed or not-exposed label. A complementary approach traces how skills are embodied in careers, using career histories to model labor flows between firms, industries and cities\cite{park2019global,frank2024network,moro2021resilience} or connecting skills taught in higher education to labor market outcomes\cite{javadian2024course,autor2022labor,chau2023connecting,borner2018skill}.

\subsection*{The mixed context of AI adoption}

Even if activities are theoretically exposed, their context mediates the effect of deployment, because AI carries both financial and adjustment costs (Fig.~\ref{fig:schematic}B). Wealthy firms invest more readily despite high licensing fees\cite{svanberg2024beyond}, so workers with the same job title and exposure score may interact with AI very differently depending on their employer. Worker expertise shapes which tools are used and how\cite{autor2025expertise}. Substantial incorporation of AI into a workflow often brings an initial productivity loss before gains are realized, following a J-curve\cite{brynjolfsson2021productivity,mcelheran2025rise}, and firms differ in how long they can tolerate it.

Variable adoption contributes to an uneven distribution of benefits\cite{capraro2024impact,hampole2025artificial}, and benefits and frictions vary by occupation, firm, experience and demographics\cite{handa2025economic,dillon2025shifting,labaschin2025extending}. AI is more likely to be used by dynamic young firms\cite{mcelheran2024ai}. That AI can perform or assist with a task is insufficient: it must also be adopted or, at minimum, firms must adjust hiring in anticipation of adoption. Where firms actually build and buy AI products diverges from where task-level exposure predicts\cite{demirev2026ai,fenoaltea2026follow}. Exposure is also silent on the gap between capability, deployment plans and actual use. Decades of research show that tool use is typically suboptimal and varied, emerging through routine adaptation driven by local norms only loosely connected to technological affordances\cite{barley1986technology,tyre1994windows}. Because use emerges through such practice drift, occupation-level averages can cancel out the within-occupation variation that matters most, which argues for pairing exposure with ethnographic and field observation and for reporting within-occupation variance.

Overcoming this barrier means combining exposure with data on installation costs, adjustment costs and organizational adaptability. Such data are hard to obtain, because firms rarely share financial decisions or workflow details. Options include many embedded case studies, work telemetry that tracks AI use in near-real time, institutions that centralize employer data under standards that sustain firms' trust, such as the Jobs and Employment Data Exchange (JEDx) initiative of the US Chamber of Commerce Foundation and the T3 Innovation Network, and partnerships with organizations that already hold data on other organizations.

\begin{table}[t]
    \centering
    \small
    \caption{\textbf{Barriers to the use of AI exposure studies and proposed solutions.}}
    \label{tbl:resolution}
    \begin{tabularx}{\textwidth}{>{\hsize=0.5\hsize}X|X}
        \toprule
        Barrier & Potential solution \\ \midrule
        `AI' and `job disruption' are ambiguous
            & $\bullet$ Include specific examples of the AI under study and state which varieties of AI are excluded. \\
            & $\bullet$ Build a model with causal structure (reduced-form or structural) for the specific disruption outcome, and explain how limitations of the exposure measure still allow valid inference. \\
            & $\bullet$ Validate exposure scores against tool-use data where possible. \\
        \midrule
        Task exposure is uncertain
            & $\bullet$ Report confidence intervals and sensitivity analyses in main figures. \\
            & $\bullet$ Specify and justify the period for which estimates are valid, referencing available AI vintages. \\
        \midrule
        Representations of workers' skills and activities are restrictive
            & $\bullet$ Supplement O*NET and job postings with workers' self-descriptions of their activities or administrative data on work content. \\
            & $\bullet$ Use regularly updated data on both workers' activities and AI capabilities. \\
            & $\bullet$ Measure time-to-competence from telemetry rather than retraining completion; treat `skills' as labels of last resort for comparability. \\
            & $\bullet$ Explain the use and implications of any taxonomy applied. \\
        \midrule
        The context of AI adoption is mixed
            & $\bullet$ Incorporate firm-level data reflecting the changing incentives for adoption. \\
            & $\bullet$ Conduct field studies across industries to test when exposure predicts supply or demand changes given work context. \\
            & $\bullet$ Merge exposure with government or corporate data on hiring, separations and AI adoption. \\
            & $\bullet$ Account for emergent use: pair exposure with ethnographic and field observation, instrument diffusion paths, and report within-occupation variance, not just averages. \\
        \bottomrule
    \end{tabularx}
\end{table}

\section*{From exposure to job loss: a research agenda}

\begin{figure}[t]
	\centering
	\includegraphics[width=\textwidth]{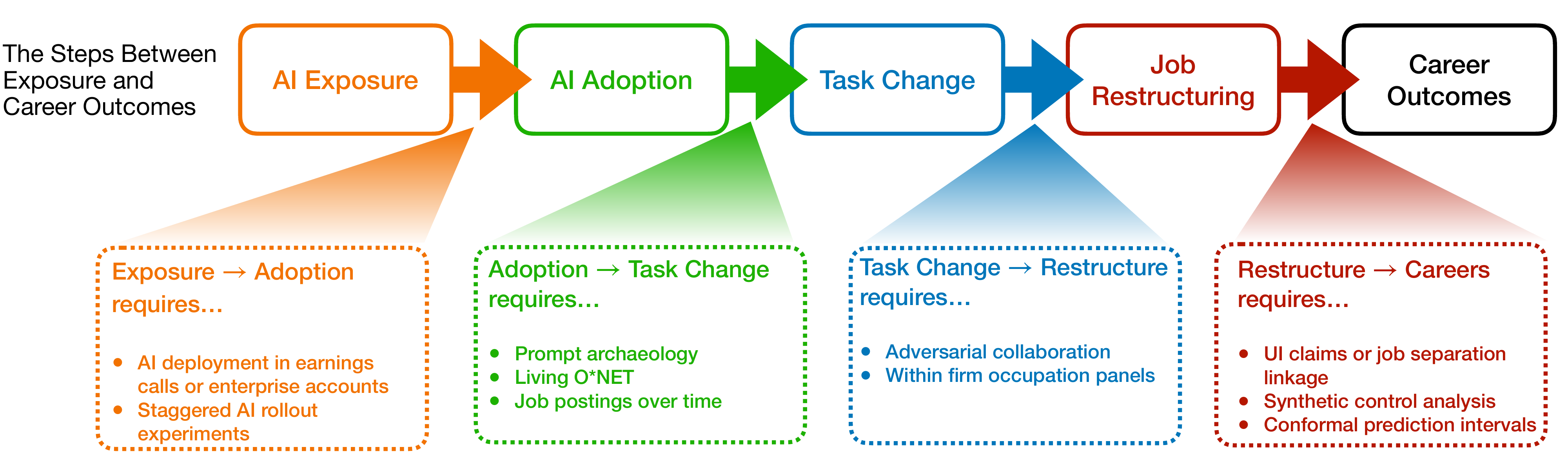}
	\caption{\textbf{A research agenda from AI exposure to job loss.} AI exposure is the first link in a chain of events that can affect career outcomes, including job loss. New data, methods and analyses are needed to test each link.}
	\label{fig:researchAgenda}
\end{figure}

Current exposure studies resemble hurricane maps: they show where storms could form, but not which will strike, how severe they will be or what path they will take. A map is indispensable for situating risk, but it is not a forecast. Yet policy makers, workers and firms routinely make decisions about training programs, hiring plans and safety nets using only the map. Closing the gap requires following a causal chain from exposure to adoption, task change, job restructuring and job loss, in which each link requires different data and methods (Fig.~\ref{fig:researchAgenda}).

\subsection*{Does exposure lead to adoption?}

Did firms actually deploy AI for the exposed tasks? No current exposure study measures firm-level deployment at scale. Three approaches could change this. First, \textit{earnings-call NLP}: AI investments increasingly appear in the earnings calls and annual reports of public companies; mining these transcripts and matching them to firm employment would yield a large-scale adoption measure without surveys. Second, \textit{procurement signals}: enterprise AI tools leave traces in IT spending disclosures and partner announcements that can proxy for adoption. Third, and most powerfully, \textit{staggered rollout natural experiments}: several major AI tools were deployed to enterprise customers in waves, so otherwise comparable firms gained access months apart. Difference-in-differences designs exploiting this staggered rollout would produce rigorous causal estimates of whether adoption, not just exposure, changes employment.

\subsection*{Does adoption change tasks?}

Exposure studies assume that a task AI could perform will change after adoption. This assumption is rarely tested, because measures of what workers do are slow-updating and survey-based. Three approaches could close the gap. In \textit{prompt archaeology}, datasets of real AI interactions reveal which tasks workers actually delegate\cite{handa2025economic}; matching them to O*NET task descriptions tests whether exposure scores predicted the right tasks, and divergences show where measurement needs revision. For \textit{a living O*NET}, LLMs could re-score each O*NET activity against current capability benchmarks every month, producing a dynamic exposure measure rather than waiting years for official updates. Finally, \textit{job-posting time series} can test task change directly: when AI absorbs a task, firms should stop requesting the corresponding skill. Tracking postings for high-exposure occupations is already partly done\cite{palmedo2026ai,teutloff2025winners} but needs to be designed explicitly around task change.

\subsection*{Does task change restructure jobs?}

When a task changes, does it eliminate a position or reshape it? The same change can mean displacement or augmentation depending on how firms reorganize work\cite{menold2026greater}, and current studies cannot tell these apart because they do not define disruption before measuring it. Two approaches can force that precision. In \textit{adversarial collaborations}, teams with opposing priors, one expecting displacement and one augmentation, study the same firm or occupation with pre-registered hypotheses; their disagreements reveal which additional data are needed. \textit{Within-firm occupation panels}, built with firms willing to share monthly headcount by occupation alongside AI usage logs, would offer the first direct test of whether task-level adoption changes employment composition. Even five firms over two years would suffice. The data already exist inside firms; what is missing is a partnership willing to share them.

\subsection*{Does job restructuring produce job loss?}

When AI reshapes jobs, who ends up unemployed, and can this be anticipated? The challenge is integration rather than scarcity. First, \textit{unemployment insurance linked to exposure}: every US state collects unemployment insurance claims by occupation, and linking them to occupation-level exposure by state and period would test whether exposure predicts unemployment while controlling for local conditions, and adoption signals from the first link could serve as instruments separating the effect of AI from coincidental trends\cite{frank2025ai}. Second, \textit{firm-level synthetic controls}: for firms identifiable as early adopters, synthetic controls built from similar non-adopting firms can provide counterfactual employment trajectories. Third, \textit{conformal prediction intervals}: because exposure scores are currently reported with false precision, conformal prediction can supply intervals with guaranteed coverage regardless of the underlying model, replacing a single misleading number with an honest range.

Together, these links describe a research program rather than a single paper, requiring collaboration among researchers, infrastructure that reflects actual AI use, and administrative statistics on career outcomes. Most of the necessary data already exist but have not been linked. Exposure is not the conclusion of the analysis but the first input to a pipeline, and closing each subsequent link is how the field can move from mapping where AI \textit{could} change work to predicting where it \textit{will}.

\section*{Guidance for policy makers and the public}

Exposure studies now regularly appear in policy briefs\cite{Gimbelaiimpact2025,treasury2024ai}, news coverage\cite{sigalos2023cnbc} and legislative testimony\cite{senateHELP2023}. An exposure score shows where work \textit{could} change as a result of AI capabilities, not whether it will, when, or by how much. Think of it as a map of technological potential, not a forecast. A high score means that AI tools exist that could perform or assist with tasks in a job. It does not mean that workers will lose their jobs, that wages will fall or that employers plan to adopt AI. Actual outcomes depend on how firms invest, how workers adapt and how labor markets respond, none of which exposure measures directly.

Readers should ask three questions of any exposure study (Box~1). What AI is being measured? A study of LLMs and one of robotics will produce different estimates for the same occupation, and neither is wrong. Is uncertainty reported? Exposure estimates carry real uncertainty about which tasks count, how they are weighted and how capabilities were assessed. A point estimate without sensitivity analysis should be treated sceptically; look for a reported range, not a headline figure. Does the study account for adoption context, distinguishing large from small employers and industries with different capacity to invest? If not, its real-world implications should be treated with caution.

Exposure data are most valuable as one input among several: embedded in causal or statistical models with labor market data, paired with evidence on adoption and use, and updated as capabilities evolve rather than treating a single vintage of scores as permanently valid. For policy makers, exposure can identify occupations or regions that deserve closer attention, but deciding what to do requires evidence on adoption rates, worker adjustment capacity and local labor market conditions. Exposure marks the territory; it does not prescribe the route.

\begin{mdframed}
\noindent\textbf{Box 1 \textbar\ A reader's checklist for AI exposure studies}
\begin{itemize}
\item \textbf{Check what is being measured.} Does the study specify which AI technology is included, and what kind of job disruption it measures? If not, treat its headline numbers with caution.
\item \textbf{Demand a range, not a number.} A precise figure such as `47\% of tasks are exposed', offered without a confidence interval or sensitivity analysis, is misleadingly precise.
\item \textbf{Ask how work was defined.} Scores built on O*NET, a useful but slow-updating government database, may not reflect how jobs have already changed; job postings can skew toward certain industries and amplify short-term trends. Ask whether the data were recent, representative and validated.
\item \textbf{Remember that exposure is not adoption.} Two workers in the same occupation at different firms may have very different experiences of AI depending on their employer's resources and willingness to invest. Aggregate scores mask these differences.
\end{itemize}
\end{mdframed}

\section*{Conclusion}

Used responsibly, exposure helps identify where work \textit{may} change; used incautiously, it becomes a false forecast of job loss, wage shifts or training needs. The barriers we describe (ambiguity about AI and disruption, unquantified uncertainty, rigid representations of work and missing adoption context) are not inevitable features of this research. They are correctable. Embedding-based representations of work, sensitivity ranges around estimates and field data on adoption can each make exposure scores more honest and more useful. For policy makers and the public, the core message is to treat exposure as a signal worth investigating, not a conclusion worth acting on alone, and to insist that uncertainty is visible, that the technology is clearly named and that adoption is distinguished from capability before drawing inferences about workers or jobs.

\bibliographystyle{naturemag}
\bibliography{main}

\section*{Author contributions}
M.R.F., D.R., M.B. and B.L. conceived the article and developed its argument. M.R.F. drafted the manuscript. All authors revised and reviewed the manuscript.

\section*{Competing interests}
D.R. is Co-lead and Director of Google's AI x Economy Research Program. B.L. is a technology leader at Levangie Labs. M.R.F. and M.B. declare no competing interests.

\end{document}